\pdfoutput=1
\documentclass[aps,pre,reprint,superscriptaddress,amsmath,amssymb,floatfix,longbibliography]{revtex4-2}

\usepackage{graphicx}
\usepackage{xcolor}
\usepackage{bm}
\usepackage[colorlinks=true,linkcolor=blue,citecolor=blue,urlcolor=blue]{hyperref}

\newcommand{\fl}{\mathrm{fl}}
\newcommand{\uro}{\epsilon_{\mathsf{u}}}%
\newcommand{\fpsixteen}{FP16}
\newcommand{\bfsixteen}{BF16}
\newcommand{\fpthirtytwo}{FP32}

\definecolor{fmtfpsixteen}{HTML}{D55E00}
\definecolor{fmtbfsixteen}{HTML}{74C0EE}
\definecolor{fmtfpthirtytwo}{HTML}{08306B}

\newcommand{\vbAbove}{4}
\newcommand{\vbBaseHi}{2.6}
\newcommand{\vbBaseHiB}{2.59}
\newcommand{\vbBaseLo}{0.02}
\newcommand{\vbBaseLoB}{0.018}
\newcommand{\vbBaseRestLo}{0.23}
\newcommand{\vbBelow}{14}
\newcommand{\vbDnuBase}{-0.49}
\newcommand{\vbDnuBfC}{9.5}
\newcommand{\vbDnuBfCm}{1.0}
\newcommand{\vbDnuMax}{0.16}
\newcommand{\vbLmix}{0.93}
\newcommand{\vbLmixr}{0.75\text{--}1.29}
\newcommand{\vbLnsB}{15}
\newcommand{\vbLnsH}{36}
\newcommand{\vbLpB}{0.50}
\newcommand{\vbLpH}{0.53}
\newcommand{\vbLtRA}{0.31}
\newcommand{\vbLtRC}{0.8}
\newcommand{\vbLtXA}{1.1\text{--}1.2}
\newcommand{\vbLtXC}{3.5\text{--}4.2}
\newcommand{\vbMixBf}{1.27\text{--}2.57}
\newcommand{\vbMixHi}{2.2}
\newcommand{\vbMixLo}{1.2}
\newcommand{\vbMixR}{1.23\text{--}2.20}
\newcommand{\vbNcond}{19}
\newcommand{\vbNcondC}{5}
\newcommand{\vbNsPred}{16\text{ and }36}
\newcommand{\vbStoreHi}{1.23}
\newcommand{\vbStoreLo}{0.037}
\newcommand{\vbTBRA}{2.59, 1.60, 1.04, 0.72}
\newcommand{\vbTBRB}{1.48, 0.75, 0.40}
\newcommand{\vbTBRC}{0.42, 0.23}
\newcommand{\vbTBXA}{1.63, 0.56, 0.12, 0.037}
\newcommand{\vbTBXB}{0.70, 0.21, 0.037}
\newcommand{\vbTBXC}{0.30, 0.081, 0.018}
\newcommand{\vbTFRA}{1.23\text{--}1.47}
\newcommand{\vbTFRB}{1.24\text{--}1.55}
\newcommand{\vbTFRC}{1.49\text{--}1.51}
\newcommand{\vbTFXA}{1.43\text{--}1.80}
\newcommand{\vbTFXB}{1.63\text{--}2.16}
\newcommand{\vbTFXC}{1.80\text{--}2.20}
\newcommand{\vbTHRA}{1.27\text{--}1.48}
\newcommand{\vbTHRB}{1.45\text{--}1.63}
\newcommand{\vbTHRC}{1.70\text{--}2.57}
\newcommand{\vbTHXA}{1.36\text{--}1.76}
\newcommand{\vbTHXB}{1.77\text{--}1.84}
\newcommand{\vbTHXC}{1.66\text{--}1.97}
\newcommand{\vbThBase}{2.6}
\newcommand{\vpChiRule}{0.03}
\newcommand{\vpEps}{1.86\pm0.08}
\newcommand{\vpMixMax}{0.61}
\newcommand{\vpMixMed}{0.28}
\newcommand{\vpMixN}{26}
\newcommand{\vpNuA}{4.29}
\newcommand{\vpNuB}{1.71}
\newcommand{\vpNuC}{0.84}
\newcommand{\vpOmA}{1.95}
\newcommand{\vpOmAx}{1.9498533}
\newcommand{\vpOmB}{1.98}
\newcommand{\vpOmBx}{1.9796908}
\newcommand{\vpOmC}{1.99}
\newcommand{\vpOmCx}{1.9900000}
\newcommand{\vpOmD}{1.97}
\newcommand{\vpOmE}{1.986}
\newcommand{\vpPLm}{0.71\pm0.15}
\newcommand{\vpPLs}{0.97\text{ and }0.93}
\newcommand{\vqFhi}{1.80}
\newcommand{\vqFlo}{1.09}
\newcommand{\vqFpOrder}{1.92\pm0.06}
\newcommand{\vqFreI}{1.39\text{--}1.49}
\newcommand{\vqFrec}{1.44}
\newcommand{\vqFrecNa}{1.58}
\newcommand{\vqFrecNd}{1.29}
\newcommand{\vqLz}{1.4}
\newcommand{\vqReNN}{450\text{--}6300}
\newcommand{\vsFBf}{1.44}
\newcommand{\vsFFp}{1.37}
\newcommand{\vsN}{24,\ 38\text{ and }66}
\newcommand{\vsNuBf}{-0.23\text{ to }{+}0.10}
\newcommand{\vsNuFp}{0.03}
\newcommand{\vsU}{0.02}
\newcommand{\vtAccN}{30}
\newcommand{\vtDivComp}{23}
\newcommand{\vtDivReps}{32}
\newcommand{\vtDivT}{0.3}
\newcommand{\vtEpsBits}{7\text{--}10}
\newcommand{\vtFlowLo}{0.02}
\newcommand{\vtLn}{12}
\newcommand{\vtMslopeLo}{1.16\text{ and }0.99}
\newcommand{\vtNminLine}{16}
\newcommand{\vtPairN}{24,\ 38,\ 66\text{ and }96}
\newcommand{\vtRepsNN}{32,\ 32,\ 16\text{ and }8}
\newcommand{\vtRtnStarts}{16}
\newcommand{\vuDbin}{4.3\text{--}7.9}
\newcommand{\vuDfl}{6.5}
\newcommand{\vuGamma}{0.361}
\newcommand{\vuKbin}{0.081\text{--}0.175}
\newcommand{\vuKfl}{0.135}
\newcommand{\vuLnu}{1.35\text{--}1.93}
\newcommand{\vuLnuPred}{1.58}
\newcommand{\vuLred}{15\text{--}50}
\newcommand{\vuLsd}{0.86\text{--}1.24}
\newcommand{\vuLth}{0.45\text{--}0.89}
\newcommand{\vuLwalk}{0.85\text{--}1.29}
\newcommand{\vuMcorr}{0.998}
\newcommand{\vuMred}{0.06\text{--}0.21}
\newcommand{\vuMslope}{1.01}
\newcommand{\vuNmaxLine}{192}
\newcommand{\vuRbfFortyEight}{4}
\newcommand{\vuRbfLast}{41}
\newcommand{\vuRbgkRate}{-0.33\text{ to }0.22}
\newcommand{\vuRchi}{0.0012}
\newcommand{\vuReps}{64}
\newcommand{\vuRfpRat}{0.014}
\newcommand{\vuRrate}{1.00\text{--}1.63}
\newcommand{\vuRrateLast}{1.63}
\newcommand{\vuWbgkD}{14\text{--}17}
\newcommand{\vuWbgkK}{73\text{--}88}
\newcommand{\vuWbgkM}{14\text{--}18}
\newcommand{\vuWctlLate}{0.78\text{--}1.12}
\newcommand{\vuWin}{37\text{ of }40}
\newcommand{\vuWinc}{0.89\text{--}1.19}
\newcommand{\vuWn}{96}
\newcommand{\vuWtrtD}{1.0\text{--}1.6}
\newcommand{\vuWtrtK}{0.5\text{--}0.9}
\newcommand{\vuWtrtM}{15\text{--}18}
\newcommand{\vvStoreRat}{44}
\newcommand{\vvTrtK}{0.60\text{--}0.75}
\newcommand{\vwDefect}{1.9}
\newcommand{\vwNlist}{24,\ 38,\ 66\text{ and }96}
\newcommand{\vwNmax}{96}
\newcommand{\vwNpair}{24}
\newcommand{\vwSdTol}{0.85\text{--}1.23}
\newcommand{\vxAa}{-0.64\text{ to }-0.41}
\newcommand{\vxSqN}{24\text{--}96}
\newcommand{\vxSqpass}{13\text{ of }14}
\newcommand{\vxTcells}{36}
\newcommand{\vxTcorr}{0.9997}
\newcommand{\vxToutIn}{8}
\newcommand{\vxToutMax}{2.0}
\newcommand{\vxToutOut}{3}
\newcommand{\vxTreps}{2304}
\newcommand{\vxTstd}{1.00\text{--}1.49}
\newcommand{\vxTwinHi}{2}
\newcommand{\vxTwinLo}{0.05}
\newcommand{\vxTwinN}{25}
\newcommand{\vxUcoll}{0.01}
\newcommand{\vxkgrow}{4.0\text{--}4.1}
\newcommand{\vxnurat}{99}
\newcommand{\vxomtop}{1.98}
\newcommand{\vyAccIn}{28}
\newcommand{\vyAccMed}{0.98}
\newcommand{\vyAccTh}{0.70\text{--}1.57}
\newcommand{\vyFlowHi}{0.08}
\newcommand{\vyNa}{38}
\newcommand{\vyNb}{24}
\newcommand{\vyStoreAmp}{0.8\text{--}9.1}
\newcommand{\vyUo}{0.08}

\begin{document}

\title{Roundoff in a lattice Boltzmann method in 16-bit arithmetic}

\author{Yuta Hasegawa}
\email{hasegawa.yuta@cc.u-tokyo.ac.jp}
\affiliation{Prometech Group, Inc., Hongo Daiichi Bldg. 8F, 3-34-3 Hongo, Bunkyo-ku, Tokyo 113-0033, Japan}
\affiliation{Information Technology Center, The University of Tokyo, 2-11-16 Yayoi, Bunkyo-ku, Tokyo 113-8658, Japan}

\begin{abstract}
Lattice Boltzmann codes can save memory by storing their populations in 16 bits while they compute in 32 bits. Here I ask what goes wrong when the arithmetic is 16 bits too. Every operation is rounded to emulated IEEE binary16 (\fpsixteen) or bfloat16 (\bfsixteen), except sums over the lattice. Converted as it stands, the method fails on a decaying shear wave. I find that the growing roundoff error acts through the conserved moments. The standard collision writes the rounding defect of its equilibrium into them. Even without this defect, the total momentum walks at random and displaces the wave. Separately, round-to-nearest biases the decay. The fully 16-bit scheme therefore needs (1)~a collision that keeps its rounding defect out of the conserved moments (here the delta-form collision), (2)~a conservation correction that restores the total mass and momentum from sums in a wider format, and (3)~stochastic rounding. The correction removes the displacement of the wave. On square lattices in \fpsixteen{} at $\omega=\vpOmA$ to $\vpOmC$ after one decay time, the relative $L_2$ error of the velocity of the fully 16-bit scheme is $\vbBaseLo$ to $\vbBaseHi$ times that of a baseline with the standard collision in 32-bit arithmetic, the custom 16-bit store of Lehmann et al.\ [Phys.\ Rev.\ E \textbf{106}, 015308 (2022)], and no correction. Against a mixed-precision scheme with the delta-form collision and the correction, this error is $\vbMixLo$ to $\vbMixHi$ times as large.
\end{abstract}
\maketitle

\section{Introduction}
\label{sec:intro}

A simulation method should give the same physics on whatever machine is available. Graphics processors and other accelerators increasingly support 16-bit floating-point formats, driven by machine-learning workloads~\cite{Croci2023}. A method that depends on 32-bit or wider arithmetic is tied to hardware that may not remain the norm. Performance portability, a consistent performance efficiency across platforms, is an established goal for codes~\cite{Pennycook2019}. By analogy, I call \emph{precision portability} the robustness of a scheme's accuracy to a narrowing of its arithmetic, and ask what a scheme must do to have it. It is measured against a mixed-precision scheme, defined below, that computes in 32 bits and stores its variables in 16 bits by stochastic rounding (SR). The main comparison of accuracy is with a baseline that computes in 32 bits and uses an existing 16-bit store.

Croci and Giles~\cite{Croci2023} addressed this question for finite-difference solutions of a linear parabolic problem, the heat equation. Under round-to-nearest (RtN), the solution stagnates once its increment per step falls below half a unit in the last place (ulp) of the solution. By contrast, SR has errors that are mean independent, in that each has zero mean given all earlier ones~\cite{Connolly2021}. Under SR, Croci and Giles~\cite{Croci2023} bound the expected root-mean-square error by the unit roundoff times a factor that depends on the dimension. At a fixed ratio of the time step $\Delta t$ to the squared grid spacing, this factor grows as $\Delta t^{-1/4}$ in one dimension as $\Delta t$ is refined. Their schemes add a computed increment to the solution, a form called the delta form. The leading error is then the rounding of that final addition, and their bounds cover it. The rounding inside the increment they bound only in the worst case, and they leave it to experiment. In practice, geophysical solvers in 16 bits use rescaling, compensated time stepping, and SR~\cite{Klower2020,Klower2022,Paxton2022}.

This paper studies a different kind of scheme, the lattice Boltzmann method (LBM). Where a finite-difference scheme stores the solution, the LBM stores at each node one population per lattice velocity, and the solution is a moment of them. As the test problem, I choose one of the same kind as that of Croci and Giles~\cite{Croci2023}, linear and parabolic in the continuum, for which a theory can be derived. It is a decaying shear wave, in which one velocity component diffuses as a scalar across the direction of the other. Roundoff perturbs the flow, and the perturbations evolve under the Navier--Stokes equations linearized about the wave, not under the heat equation.

Low-precision storage is already in use for the LBM. The method is memory-bound, so codes store the populations as deviations from a reference state~\cite{Skordos1993}, in 16 bits rounded to nearest, and compute in 32 bits in a fixed order of operations~\cite{Lehmann2022}. In contrast to these codes, here every operation of the LBM is rounded to 16 bits. The exceptions are the sums of the mass and the momentum over the lattice, which a conservation correction accumulates once per step in a wider format. I call this the \emph{fully 16-bit scheme}. The configuration with 32-bit arithmetic and 16-bit storage, which I call the \emph{mixed-precision scheme}, serves as the control that isolates the arithmetic. Like the codes of Lehmann et al.~\cite{Lehmann2022}, it computes in 32 bits and stores shifted populations in 16 bits. It differs from them in the rounding of the store, by SR where theirs rounds to nearest, and in the collision and operation order. The store rounds by SR because an RtN store is itself biased (Sec.~\ref{sec:square}), most in bfloat16 (\bfsixteen). SR rounding has zero mean and bounded variance by construction (Sec.~\ref{sec:rounding}). With an SR store, the two schemes differ only in the arithmetic. The collisions and operation order of the mixed-precision scheme are those of the fully 16-bit scheme. An error that it shares with the fully 16-bit scheme is attributed to the rounding of the stored populations, and an error that it lacks to the rounding inside the update. The main comparison is with a baseline, the Bhatnagar--Gross--Krook (BGK) collision in 32-bit arithmetic with a 16-bit store of Lehmann et al.~\cite{Lehmann2022} and no correction (Sec.~\ref{sec:rounding}).

Besides the wave, the populations carry kinetic modes and both the mass and the momentum of the fluid. The mass and momentum stay uniform in exact arithmetic. Rounding acts on the populations and couples what exact arithmetic separates, through two structures of the scheme. The collision rebuilds the conserved moments, and the BGK collision writes the rounding of its equilibrium back into them (Sec.~\ref{sec:writeback}). The conserved totals of the fluid walk at random, and their mean flow displaces the wave (Sec.~\ref{sec:walk}). The heat equation with fixed boundary values, the problem of Croci and Giles~\cite{Croci2023}, lacks this walk. Fluctuating lattice Boltzmann schemes confine their noise to nonconserved moments~\cite{Adhikari2005,Dunweg2007}, whereas roundoff acts on the conserved ones. These mechanisms are studied on the smallest lattice that carries both structures, the two-dimensional nine-velocity lattice on $1\times N$ nodes, a pseudo-one-dimensional case in which the scheme separates into the scalar and the fluid in exact arithmetic (Sec.~\ref{sec:model}). As a result, I find three conditions. The first is a collision that keeps the defect of its equilibrium out of the conserved moments (Sec.~\ref{sec:writeback}), and the second a conservation correction that restores the conserved totals (Sec.~\ref{sec:corr}). The third is SR, because RtN either stops the decay of the wave or biases it (Sec.~\ref{sec:rtn}). Square lattices of $N\times N$ nodes test the results in two dimensions and carry the comparison with the baseline and with the mixed-precision scheme (Sec.~\ref{sec:square}).

\section{Scheme, rounding, and measurement}
\label{sec:model}

\subsection{Lattice and storage}

Every scheme here uses the two-dimensional nine-velocity (D2Q9) lattice on $N_x\times N_y$ periodic nodes. It has grid spacing $\Delta x$, time step $\Delta t$, $c=\Delta x/\Delta t$, velocities $\bm c_i$ and weights $w_i=4/9$ (rest), $1/9$ (axis), and $1/36$ (diagonal). Lengths are given in units of $\Delta x$, times in units of $\Delta t$, and velocities in units of $c$. The node coordinates $x$ and $y$ and the step count $t$ are therefore integers. The populations $f_i$ relax at the rate $\omega$ toward the equilibrium
\begin{equation}
  f^{\mathrm{eq}}_i=w_i\rho\Bigl[1+3\,\bm c_i\cdot\bm u+\frac92(\bm c_i\cdot\bm u)^2-\frac32|\bm u|^2\Bigr],
  \label{eq:feq}
\end{equation}
with the density $\rho=\sum_if_i$ and the momentum $\rho\bm u=\sum_i\bm c_if_i$. The rate sets the viscosity,
\begin{equation}
  \nu=\frac13\Bigl(\frac{1}{\omega}-\frac12\Bigr) ;
  \label{eq:nu}
\end{equation}
low viscosity corresponds to $\omega$ close to 2.

In the rest state ($\rho=1$, $\bm u=0$), $f_i=w_i$, and $f_i$ departs from $w_i$ by a small fraction at low Mach number, $|\bm u|\ll1$. The populations are therefore stored as deviations from the rest state~\cite{Skordos1993}, so that the 16-bit significand holds the departure and not $w_i$. Lehmann et al.~\cite{Lehmann2022} found this shifting essential for 16-bit storage. Here, the deviations are also multiplied by 36, which gives the shifted populations
\begin{equation}
  F_i\equiv36\,(f_i-w_i) .
  \label{eq:F}
\end{equation}
The factor 36 turns the weights into $W_i\equiv36\,w_i=16$, 4, and 1, powers of two, so a multiplication by them is exact in any binary floating-point format, barring overflow. With the density deviation $\delta\rho\equiv\rho-1=\sum_iF_i/36$, Eq.~\eqref{eq:feq} becomes
\begin{equation}
  F^{\mathrm{eq}}_i=W_i\Bigl\{\delta\rho+\rho\Bigl[3\,\bm c_i\cdot\bm u+\frac92(\bm c_i\cdot\bm u)^2-\frac32|\bm u|^2\Bigr]\Bigr\}.
  \label{eq:Feq}
\end{equation}
Every scheme here computes every operation on $F_i$ and $W_i$, and no operation adds $w_i$ back. The 16-bit formats are IEEE binary16 (\fpsixteen) and bfloat16 (\bfsixteen), whose unit roundoffs are $\uro=2^{-11}$ and $\uro=2^{-8}$, respectively. A hat marks a value that the scheme computes. That is, $\hat{\,\cdot\,}=\fl(\cdot)$, where $\fl$ is the rounding to the working format~\cite{Higham2002}, applied to each operation in the order written. Thus, $\hat F_i$ is the stored population. A hat also marks a quantity measured from the runs. Prescribed parameters such as $\omega$ carry no hat. Nor do the constants $W_i$, the components of $\bm c_i$, the coefficients $9/2$, 3, and $3/2$, and the divisors 36 and 12, all of which both formats hold exactly.

On $1\times N$ nodes ($N_x=1$, $N_y=N$), every field depends only on $y$, and streaming moves the populations only along $y$. The three populations with the same $c_{iy}$ then stream together. Their sums form a one-dimensional fluid that carries the mass and the momentum along $y$. Their first moments in $c_{ix}$ form an advection--diffusion scheme for the scalar $\rho u_x$, advected by the velocity $u_y$ of that fluid. In exact arithmetic, the fluid evolves on its own, and the scalar feeds nothing back to it. This holds for every collision used here, as checked in exact rational arithmetic~\cite{lbmlpRepo}. Rounding, which acts on the individual populations, couples them both ways. A shear wave $u_x(y)$ is a wave of the scalar on a fluid at rest.

\subsection{Rounding and reference runs}
\label{sec:rounding}

In the fully 16-bit scheme, the result of every sum, product, and quotient is rounded to the 16-bit format before it is used. The step has no wider accumulator. The one exception is the conservation correction of Sec.~\ref{sec:corr}, which accumulates the sums of the mass and the momentum over the lattice once per step in a wider format, double precision in the runs. Constants such as $\fl(2-\omega)$ are computed in double precision at initialization and rounded once to the 16-bit format. The increments of the correction are computed in double precision at every step and also rounded once. The 16-bit arithmetic is emulated by evaluating each operation in a format of at least $2p+2$ bits and rounding the result once~\cite{Higham2019,Fasi2023}. Here, $p$ is the number of significand bits of the 16-bit format. For RtN, this gives correct rounding~\cite[Table~I]{Roux2014}. RtN returns the nearest 16-bit number, with ties to even. SR~\cite{Connolly2021} rounds a value $v$ to one of its two neighbors $v_-\le v\le v_+$ in the 16-bit format, to $v_+$ with probability $(v-v_-)/(v_+-v_-)$. Its error has zero mean, and the errors of successive operations are mean independent. Subnormal numbers are kept. SR takes its probability from the double-precision result, exactly for products and to within $2^{-(53-p)}$ ulp otherwise.

The mixed-precision scheme computes the collision in IEEE single precision (\fpthirtytwo) with RtN, and then rounds every population once to the 16-bit format, by SR, or by RtN in one comparison of Sec.~\ref{sec:square}. The baseline is the BGK collision in \fpthirtytwo{} with the FP16C store of Lehmann et al.~\cite{Lehmann2022} and without the correction. FP16C is their 16-bit format with 4 exponent bits and 12 significand bits, counting the implicit bit, which stores $f_i-w_i$ and rounds to nearest. The mixed-precision scheme thus computes in \fpthirtytwo{} and stores in 16 bits as the baseline does, differs from it in the collision, in the correction and in the format and rounding of the store, and differs from the fully 16-bit scheme only in the arithmetic. In every scheme, the rounding of the stored populations is the last operation of a step and is called the \emph{store}. Each run has a reference run in double precision that starts from the same rounded initial state and uses the same rounded constants, so that the two runs differ only by roundoff. Such reference runs are needed because, even in exact arithmetic, the LBM departs from the analytical solution by its truncation error, in which the roundoff would be hidden. The runs use $\omega=\vpOmA$, $\vpOmB$ and $\vpOmC$. These labels stand for rates set in Sec.~\ref{sec:meas}. Some tests use other values of $\omega$, which are given with each test in Secs.~\ref{sec:results} and \ref{sec:square}.

\subsection{Collisions}

The standard BGK collision forms the density deviation $\delta\hat\rho$, density $\hat\rho$, and velocity $\hat{\bm u}$ from the moments of $\hat F_i$ (see the Appendix). It rebuilds the equilibrium of Eq.~\eqref{eq:Feq} with its velocity polynomial in nested (Horner) form,
\begin{equation}
  \hat F^{\mathrm{eq}}_i=W_i\Bigl\{\delta\hat\rho+\hat\rho\Bigl[\Bigl(\frac92\,\bm c_i\cdot\hat{\bm u}+3\Bigr)\bm c_i\cdot\hat{\bm u}-\frac32\,\hat{\bm u}\cdot\hat{\bm u}\Bigr]\Bigr\},
  \label{eq:Feqhat}
\end{equation}
and relaxes every population toward it. The postcollision population is
\begin{equation}
  \hat F^\ast_i=\hat F^{\mathrm{eq}}_i+\bigl(\hat\sigma\hat F^{\mathrm{neq}}_i-\hat F^{\mathrm{neq}}_i\bigr) ,\qquad \hat F^{\mathrm{neq}}_i=\hat F_i-\hat F^{\mathrm{eq}}_i ,
  \label{eq:coll}
\end{equation}
where $\hat F^\ast_i$ is the postcollision population, here and hereafter. The constant $\hat\sigma=\fl(2-\omega)$ is computed in double precision and rounded once. The difference $2-\fl(\omega)$ would lose relative accuracy when $\omega$ is close to 2. At \mbox{$\omega\ge\vpOmA$}, the rounding of $\hat\sigma$ shifts the viscosity of every run and of its reference run alike by $\vsNuBf\%$ in \bfsixteen{} and by at most $\vsNuFp\%$ in \fpsixteen{}. Since \mbox{$\nu=\sigma/[6(2-\sigma)]$} with $\sigma=2-\omega$, the relative shift is $2/\omega$ times the relative rounding error of $\hat\sigma$, so it stays below about $\uro$. In exact arithmetic, Eq.~\eqref{eq:coll} is $F^{\mathrm{eq}}_i+(1-\omega)F^{\mathrm{neq}}_i$. Streaming then moves $\hat F^\ast_i$ to the neighboring node.

A two-relaxation-time (TRT) collision~\cite{Ginzburg2008} relaxes the even and the odd part of the nonequilibrium population at two rates. The parts are $\hat F^{\mathrm{neq}\pm}_i=(\hat F^{\mathrm{neq}}_i\pm\hat F^{\mathrm{neq}}_{\bar\imath})/2$, where $\bar\imath$ is the direction opposite to $i$. The even part relaxes at $\omega$, as in BGK, and the odd part at $\omega_-$, where~\cite{Ginzburg2008}
\begin{equation}
  \omega_-=2-\omega ,\qquad \Lambda\equiv\Bigl(\frac{1}{\omega}-\frac12\Bigr)\Bigl(\frac{1}{\omega_-}-\frac12\Bigr)=\frac14 .
  \label{eq:trtrate}
\end{equation}
The rounded value of $\omega_-$ is then equal to $\hat\sigma$ of Eq.~\eqref{eq:coll}, and the postcollision population is
\begin{align}
  \hat F^\ast_i=\hat F^{\mathrm{eq}}_i+\bigl[&\bigl(\hat\sigma\hat F^{\mathrm{neq}+}_i-\hat F^{\mathrm{neq}+}_i\bigr)\nonumber\\
  +&\bigl(\hat F^{\mathrm{neq}-}_i-\hat\sigma\hat F^{\mathrm{neq}-}_i\bigr)\bigr].
  \label{eq:trt}
\end{align}

The collisions above rebuild each population from the rounded moments, so rounding breaks the conservation of mass and momentum at each node. Instead, a collision in delta form computes a change first and then adds it to the stored population, as the schemes of Croci and Giles~\cite{Croci2023} do. The change of the present \emph{delta-form collision} carries no mass and no momentum in exact arithmetic. It is built from the projected nonequilibrium part $\hat F^{\mathrm{neq}\prime}_i$, which is $\hat F^{\mathrm{neq}}_i$ with its density and momentum removed,
\begin{align}
  \hat F^{\mathrm{neq}\prime}_i&=\hat F^{\mathrm{neq}}_i-W_i\Bigl[\sum_k\hat F^{\mathrm{neq}}_k/36\nonumber\\
  &\qquad+\bm c_i\cdot\Bigl(\sum_k\bm c_k\hat F^{\mathrm{neq}}_k/12\Bigr)\Bigr],\nonumber\\
  \hat F^\ast_i&=\hat F_i+\bigl(\hat\sigma\hat F^{\mathrm{neq}\prime}_i-2\hat F^{\mathrm{neq}\prime}_i\bigr),
  \label{eq:proj}
\end{align}
which is the BGK collision in exact arithmetic, where the removed part is zero.

\subsection{Flow and measurement}
\label{sec:meas}

The flow is the decaying shear wave with a uniform flow $\bm U_0=(U_{0x},U_{0y})$ superposed,
\begin{equation}
  u_x=U\sin ky+U_{0x},\qquad u_y=U_{0y},\qquad k=\frac{2\pi}{N_y},
  \label{eq:flow}
\end{equation}
whose amplitude decays as $e^{-\nu k^2t}$ while the wave is carried along $y$ at $U_{0y}$. The periodic box holds one wavelength. The wave varies along $y$. A uniform flow $U_{0y}$ is across the wave, and a uniform flow $U_{0x}$ is along $x$. The total mass $M=\sum\hat F_i$ and the total momentum $\bm J=\sum\bm c_i\hat F_i$ are sums over all nodes and populations. Section~\ref{sec:results} uses $1\times N$ nodes. Section~\ref{sec:square} uses $N\times N$ nodes. For the shear wave, $N_x$ then sets only how many independently rounded nodes share a value of $y$. Unless stated, every run uses $U=\vyUo$, and the runs of Secs.~\ref{sec:walk} and \ref{sec:rtn} also use $\omega=\vpOmA$ and the delta-form collision. Every condition is listed in the repository~\cite{lbmlpRepo}.

Replicas start from independent SR roundings of the exact initial populations, so each population departs from its exact value by less than one ulp. There are $\vuReps$ replicas on $1\times N$ nodes unless stated, and $\vtRepsNN$ on $N\times N$ nodes with $N=\vwNlist$, more at $\omega=\vpOmA$ without a uniform flow. RtN is deterministic, so runs from one start are identical. Under RtN, the replicas therefore differ in the start. Replica $r$ starts from the wave shifted by $r/N_r$ grid spacings, where $N_r$ is the number of replicas, $\vtRtnStarts$ on $1\times N$ nodes. On $1\times N$ nodes, the shifted wave is rounded to nearest. On $N\times N$ nodes, a start rounded to nearest would be the same at every node of a row, the deterministic steps would keep it so, and the run would repeat the $1\times N$ run. There, the shifted wave is instead rounded up or down at random, independently at each node, and each population then lies within one ulp of its exact value.

The Fourier coefficient of $u_x$ at $k$ gives the amplitude (its modulus) and the phase. The amplitude has the relative error $\hat a$ against the reference run. The phase error $\hat\theta$, the phase relative to the reference run, measures the displacement $\hat\theta/k$ of the wave. Let $\lambda=\nu k^2$ be the exact decay rate, and let
\begin{equation}
  \chi\equiv\frac{\nu k^2}{\uro};
  \label{eq:chi}
\end{equation}
$\chi$ is the fraction by which the wave decays per step in units of $\uro$. The rates $\omega=\vpOmAx$ and $\vpOmBx$ are set by $\chi=\vpChiRule$ in \bfsixteen{} with $k=2\pi/38$ and $2\pi/24$, respectively. With $\omega=\vpOmCx$, they give $\nu=\vpNuA\times10^{-3}$, $\vpNuB\times10^{-3}$ and $\vpNuC\times10^{-3}$. The three rates are labeled $\omega=\vpOmA$, $\vpOmB$ and $\vpOmC$. A \emph{kick} is the change of a quantity of the whole lattice, such as a conserved total or the amplitude or phase of the wave, by the roundoff of one SR step at all nodes. It is one random number per step for the lattice, not a quantity of a node. Two variances of kicks enter the predictions below. The first, $\kappa$, is the variance of the kick of the relative amplitude in units of $\uro^2/(N_xN_y)$. The second, $D$, is the variance of the kick of the total momentum $J_y$ in units of $\uro^2$. Both are sampled over repeated single SR steps from states along the double-precision trajectory, and neither is fitted to the runs.

Errors are taken after one decay time, $t=1/(\nu k^2)$ for the shear wave. They are taken against the reference run, which excludes the truncation error of the LBM. The relative $L_2$ error of the velocity~\cite{Lehmann2022} over all nodes is
\begin{equation}
  \epsilon_u\equiv\Bigl(\frac{\langle|\hat{\bm u}-\bm u_{\mathrm{ref}}|^2\rangle}{\langle|\bm u_{\mathrm{ref}}-\bm U_0|^2\rangle}\Bigr)^{1/2} ,
  \label{eq:eu}
\end{equation}
where the averages also run over the replicas. For the wave itself, the decay is separated from the phase. The decay of the amplitude over the run gives an effective viscosity~\cite{Geier2015}, and its relative difference from that of the reference run is the viscosity error,
\begin{equation}
  \delta_\nu\equiv-\ln(1+\hat a) .
  \label{eq:dnu}
\end{equation}
To first order, $\delta_\nu=-\hat a$, so a loss of amplitude gives a positive $\delta_\nu$. Under SR, $\delta_\nu$ and $\hat\theta$ are random. The quantities reported are the mean $\langle\delta_\nu\rangle$, the scatter of $\delta_\nu$ (its standard deviation over the replicas), and $\hat\theta_{\mathrm{rms}}$. Here, a mean is called \emph{resolved} when its magnitude is at least 3 times its standard error over the replicas. For this wave, the scheme itself errs in the viscosity and not in the phase. Without a uniform flow, its viscosity exceeds the exact one by the fraction $k^2/12$ at $\omega=\vpOmA$ and $\vpOmB$ for every $U$ tested. This is the error of the consistently initialized wave for a collision with $\Lambda\approx0$ and small $\nu$, as BGK and the delta-form collision have near $\omega=2$~\cite{DuboisLallemand2009}. The start from equilibrium populations adds a transient of the same size, which $k^2/12$ excludes. A uniform flow across the wave changes the viscosity by the fraction $-3U_{0y}^2$ ($\vwDefect\%$ at $U_{0y}=\vyFlowHi$). This is the cubic-velocity error of the D2Q9 equilibrium. On $1\times N$ nodes, it arises because the equilibrium of the scalar scheme is linear, not quadratic, in $u_y$. At $U_{0y}=\vyFlowHi$, this defect exceeds $k^2/12$ on every lattice used here, so comparisons with $k^2/12$ hold only without a uniform flow. Lattices are refined at a fixed lattice viscosity and a fixed $U$, so the Reynolds number $\mathrm{Re}=UN_y/\nu$ grows as $N$.

Every stage of the study was carried out by an AI coding agent, Claude Code (Anthropic). It wrote the emulator of low-precision arithmetic, the simulation drivers, the analysis scripts and the scripts that generate every number and figure, ran the simulations and analyses, and drafted the text. The study began with Claude Opus 5. Claude Opus 5.5 and Claude Fable 5.2 were adopted at the author's discretion. The author posed the research question, set the scope, decided which claims to make and which to withdraw, checked every result and claim, and approved every change to the code and the text. Every number in the text is generated from the committed run records~\cite{lbmlpRepo}.
\label{sec:methods}

\section{Growth of roundoff and the conditions that counter it}
\label{sec:results}

This section identifies how roundoff grows for the shear wave on $1\times N$ nodes and arrives at the three conditions on the scheme. This lattice is the smallest on which the scheme separates into the scalar and the fluid in exact arithmetic (Sec.~\ref{sec:model}). The growth is described through three kinds of modes of the one-step map of a periodic lattice, linearized about the decaying wave. Roundoff added each step behaves differently in each kind. The predictions built on this description are tested below.

The first kind is the kinetic modes. Without a uniform flow, they decay per step by the factor $|1-\omega|$ with a single relaxation rate and by $|1-\omega_\alpha|$ with several rates $\omega_\alpha$. The variance of the roundoff in them therefore saturates at $1/[1-(1-\omega)^2]=1/[\omega(2-\omega)]$ times the variance added per step, a factor that is large near $\omega=2$. The same factor holds for the noise that fluctuating lattice Boltzmann schemes~\cite{Adhikari2005,Dunweg2007} add to these modes, whereas no noise is added here.

The second kind is the hydrodynamic modes with $k\neq0$, including the wave. They decay slowly, so roundoff accumulates in them as a martingale until the mode has decayed. Croci and Giles~\cite{Croci2023} bound this mechanism for the rounding of the final addition. For the LBM, this study examines the rounding inside the increment as the difference between the fully 16-bit and the mixed-precision scheme.

The third kind is the conserved totals ($k=0$). They are not damped at all, so roundoff in them walks without bound. Croci and Giles~\cite{Croci2023} fix the boundary values, which removes this mode. In contrast, the periodic box of this study keeps it. With an even number of nodes along $y$, the scheme conserves a further total, the staggered momentum
\begin{equation}
  G_y=\sum(-1)^{y+t}c_{iy}\hat F_i ,
  \label{eq:Gy}
\end{equation}
where the sum runs over all nodes and populations. The collision conserves the momentum at every node, where all populations share the sign $(-1)^{y+t}$. A population with $c_{iy}=\pm1$ moves one node along $y$ per step, so the parity of $y+t$ stays the same along its path, and populations with $c_{iy}=0$ do not enter the sum. The periodic wrap keeps this parity only for an even number of nodes. With an even number along $x$, the same argument gives a conserved $G_x=\sum(-1)^{x+t}c_{ix}\hat F_i$. On $1\times N$ nodes, $G_x$ is $\pm J_x$, so only $G_y$ is new. Lattice gases have conserved quantities of this origin~\cite[Sec.~5.4]{Ginzburg2008}, and exact rational arithmetic confirms both staggered momenta for every collision used here~\cite{lbmlpRepo}. Section~\ref{sec:corr} returns to their walk.

For the wave under SR, each step adds to the relative amplitude a kick of variance $q=\kappa\uro^2/(N_xN_y)$, whose mean is zero to first order in $\uro$. Because SR errors are mean independent, the kicks of successive steps add in variance. The relative deviation of the amplitude from that of the reference run is a martingale of variance $qt$ after $t$ steps, as long as the deviation stays small enough to propagate linearly. After one decay time, its standard deviation is
\begin{equation}
  \mathrm{sd}(\hat a)=\uro\Bigl(\frac{\kappa\,N_y^2}{4\pi^2\nu\,N_xN_y}\Bigr)^{1/2},
  \label{eq:sd}
\end{equation}
which grows as $N^{1/2}$ on $1\times N$ nodes and does not change with $N$ on $N\times N$ nodes. Croci and Giles~\cite{Croci2023} bound the global error from the final addition by a sum of such terms over all modes. Lattices are refined here at a fixed lattice viscosity, that is, at a fixed ratio $\Delta t/\Delta x^2$, and the term of the lowest mode then scales as Eq.~\eqref{eq:sd}. In one dimension, their bound grows as $\Delta t^{-1/4}\propto N^{1/2}$, as Eq.~\eqref{eq:sd} does on $1\times N$ nodes.

Two factors of Eq.~\eqref{eq:sd} change with $\omega$, namely $\nu$ and $\kappa$. At a fixed lattice, $\nu$ falls $\vxnurat$-fold from $\omega=1$ to $\vxomtop$, and so does $\chi$, the decrement per step in units of $\uro$. Over the same range, $\kappa$ grows by a factor of $\vxkgrow$ with BGK but not with the delta-form collision. The collision therefore changes only $\kappa$. Sections~\ref{sec:writeback} and \ref{sec:corr} examine the write-back of the collision and the walks of the conserved totals, with every run under SR. Section~\ref{sec:rtn} then replaces SR by RtN to examine what fails.

\subsection{Write-back, the store floor,\texorpdfstring{\protect\\}{} and the delta-form collision}
\label{sec:writeback}

If the operations after the equilibrium are exact, the first moment of Eq.~\eqref{eq:coll} is
\begin{equation}
  \sum_i\bm c_i\hat F^\ast_i=\sum_i\bm c_i\hat F_i+\omega\Bigl(\sum_i\bm c_i\hat F^{\mathrm{eq}}_i-\sum_i\bm c_i\hat F_i\Bigr),
  \label{eq:identity}
\end{equation}
with exact sums. The zeroth moment obeys the same identity. In exact arithmetic, the equilibrium has the stored momentum. Rebuilt through the rounded velocity and the rounded polynomial of Eq.~\eqref{eq:Feqhat}, its first moment differs from that of $\hat F_i$ by a defect of order $\uro$ per node. Equation~\eqref{eq:coll} writes $\omega$ times this defect into the conserved momentum. Thus, the variance added per step is $\omega^2$ times a variance fixed by the state. In TRT, the momentum is carried by the odd part and the mass by the even part, so Eq.~\eqref{eq:trt} writes back $\omega_-$ times the momentum defect and $\omega$ times the mass defect. What avoids the write-back is an increment built without momentum. The delta-form collision removes the momentum of $\hat F^{\mathrm{neq}}_i$ before it is multiplied. The rounding of the increment and of the final addition remains.

For the conserved totals and the wave mode, the rounding of the final addition is the leading error of the two, as in the delta form of Croci and Giles~\cite{Croci2023}. If only the final addition is rounded by SR, each stored population $\hat F_i$ adds a variance set by its ulp to every total of the populations. This variance is the \emph{store floor} of that total. The store is the SR rounding of the final addition as its result is stored in the 16-bit format, and the floor is predicted from the ulp of the stored values, not measured or fitted. A change $\delta\hat F_i$ at the node $(x,y)$ changes $J_y$ by $c_{iy}\,\delta\hat F_i$. To first order, it changes $u_x$ at that node by $c_{ix}\,\delta\hat F_i/36$. Through the Fourier coefficient of Sec.~\ref{sec:meas}, this changes the relative amplitude of the wave by $2\sin(ky)\,c_{ix}\,\delta\hat F_i/(36N_xN_yA)$. Here, $A$ is the amplitude of the state the step starts from, $Ue^{-\lambda t}$ up to the truncation error. As defined in Sec.~\ref{sec:meas}, $D$ and $\kappa$ are the variances of the kicks of $J_y$ and of the relative amplitude of the wave, respectively. Without a uniform flow, their floors, in units of $\uro^2$ and $\uro^2/(N_xN_y)$, are
\begin{equation}
  \begin{aligned}
    D_{\mathrm{st}}&=\frac{1}{6\uro^2}\sum_{x,y}\sum_ic_{iy}^2\,\mathrm{ulp}\bigl(\hat F_i(x,y)\bigr)^2,\\
    \kappa_{\mathrm{st}}&=\frac{N_xN_y}{6\uro^2}\sum_{x,y}\sum_i\Bigl(\frac{2\sin(ky)\,c_{ix}}{36N_xN_yA}\Bigr)^2\mathrm{ulp}\bigl(\hat F_i(x,y)\bigr)^2,
  \end{aligned}
  \label{eq:floor}
\end{equation}
per step. Each floor is one number for the lattice. The floor of $J_x$ is the sum of $D_{\mathrm{st}}$ with $c_{ix}^2$ in place of $c_{iy}^2$, and that of the mass is the same sum without the weight. Equation~\eqref{eq:floor} assumes that each value before rounding is spread over the spacing between its two neighbors, $\mathrm{ulp}$ apart, where its rounding by SR has mean variance $\mathrm{ulp}^2/6$. This needs an increment of at least the order of the spacing. Smaller increments $\delta$ are rounded with a variance of about $|\delta|\,\mathrm{ulp}$, so Eq.~\eqref{eq:floor} is not a lower bound.

A binade is the interval between consecutive powers of two. For a value $x$ spread log-uniformly over a binade, the mean of $\mathrm{ulp}(x)^2/(6x^2)$ is $\gamma\uro^2$ with \mbox{$\gamma=1/(4\ln2)=\vuGamma$}. The floors then have a closed form, an average over the binade. On $1\times N$ nodes without a uniform flow, the diagonal populations carry $\pm3u_x$ [Eq.~\eqref{eq:Feq}], so \mbox{$D_{\mathrm{st}}=18\gamma NA^2=\vuDfl\,NA^2$}. The populations with $c_{ix}\neq0$ give $\kappa_{\mathrm{st}}=3\gamma/8=\vuKfl$. With the exact ulp of the stored values, $D_{\mathrm{st}}/(NA^2)$ and $\kappa_{\mathrm{st}}$ are constants that lie in the ranges $\vuDbin$ and $\vuKbin$, depending on the position of $A$ within its binade.

\begin{figure}
\includegraphics{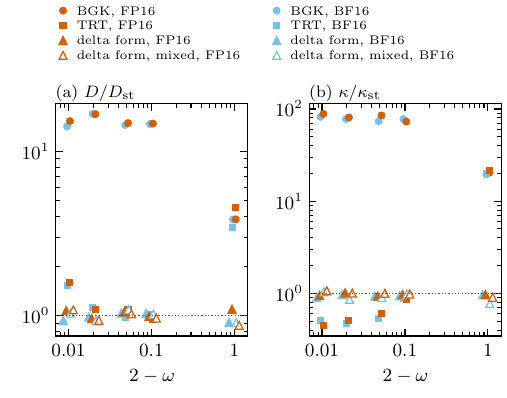}
\caption{\label{fig:wb}Variance of the kick in one SR step over its store floor [Eq.~\eqref{eq:floor}] against $2-\omega$, (a) $D/D_{\mathrm{st}}$ for the total momentum $J_y$ and (b) $\kappa/\kappa_{\mathrm{st}}$ for the relative amplitude of the wave. Fully 16-bit scheme unless marked. Dotted line, the store floor. Steps from the state at $\lambda t=0.6$ on $1\times\vuWn$ nodes without a uniform flow. Points at the same $\omega$ are shifted slightly apart.}
\end{figure}

Figure~\ref{fig:wb} compares single SR steps on $1\times\vuWn$ nodes at $U=\vyUo$ with the store floor. The delta-form collision sits on the store floor, whereas BGK lies above it at \mbox{$\omega\ge1.9$}. The variances of the kicks of $J_y$, $J_x$ and the total mass, and $\kappa$, are $\vuWinc$ times their floors, and $\vuWin$ values lie within $0.9$--$1.1$. At $\omega\ge1.9$, $D$ and $\kappa$ of BGK are $\vuWbgkD$ and $\vuWbgkK$ times their floors, and the variance of the mass is $\vuWbgkM$ times its floor.

TRT writes back nearly all of the mass defect and little of the momentum defect. The variance of the mass is $\vuWtrtM$ times its floor at $\omega\ge1.9$, while $D$ and $\kappa$ are $\vuWtrtD$ and $\vuWtrtK$ times their floors. From the start at $U=\vxUcoll$, its $\kappa$ falls to $\vvTrtK\,(2-\omega)$, below the floor, because $\hat F_{\bar\imath}$ and $\hat F^{\mathrm{eq}}_{\bar\imath}$ then lie in one binade and their difference is exact. The defect of the mixed-precision scheme is of the size of the \fpthirtytwo{} spacing. This scheme sits near the floor, with $\vuWctlLate$ times the floor at $\lambda t=0.6$. The excess of BGK is the rounding inside the collision, written back as Eq.~\eqref{eq:identity} states. The first condition is therefore that the collision keep the defect of its equilibrium out of the conserved moments in 16-bit arithmetic. TRT is tested in single steps only, and every run with the conservation correction uses the delta-form collision.

\begin{figure}
\includegraphics{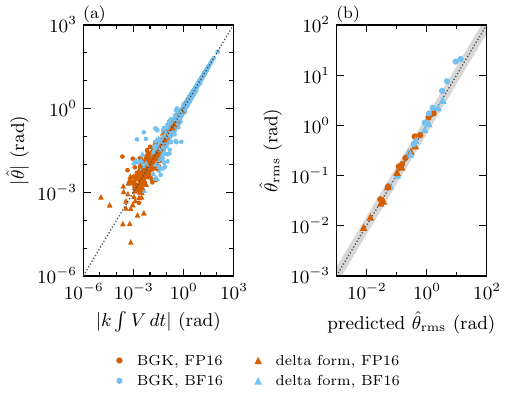}
\caption{\label{fig:walk}Walk of the mean flow under SR on $1\times N$ nodes after one decay time, fully 16-bit scheme without the conservation correction and without a uniform flow, $\omega=\vpOmA$ and $\vpOmB$. (a) $|\hat\theta|$ against $k$ times the magnitude of the integrated mean flow on log axes, one point per replica. (b) Measured against predicted $\hat\theta_{\mathrm{rms}}$ [Eq.~\eqref{eq:walk}]. Dotted lines, equality; band, factor of 1.5.}
\end{figure}

\subsection{Walks of the conserved totals and the conservation correction}
\label{sec:walk}

In exact arithmetic, the scheme conserves the total momentum $J_y$ of a periodic direction. Rounding breaks this conservation. Under SR, each step $s$ adds to $J_y$ a kick, $\xi_s$, of zero mean and variance $\uro^2D(s)$, mean independent of earlier kicks. The mean velocity $V=J_y/(36N_xN_y)$ across the wave therefore walks at random. On $1\times N$ nodes, $J_y$ is the momentum of the one-dimensional fluid of Sec.~\ref{sec:model}, which is zero for the wave without a uniform flow. Its walk is fed by the rounding of the diagonal populations, which carry the scalar. The wave is carried by the mean flow, so its displacement, $X$, is the time integral of $V$, $X(t)=\sum_{s\le t}V(s)=\sum_{s\le t}\xi_s(t-s+1)/(36N_xN_y)$. The phase $\theta=kX$ has the variance
\begin{equation}
  \mathrm{Var}\,\theta(t)=\Bigl(\frac{k\,\uro}{36\,N_xN_y}\Bigr)^2\sum_{s\le t}D(s)\,(t-s+1)^2 .
  \label{eq:walk}
\end{equation}
While $D$ is constant, this grows as $t^3$, which is Brouwer's $t^{3/2}$ law for the root mean square of an integrated random walk~\cite{Brouwer1937}. $D$ falls with the square of the amplitude, as $e^{-2\lambda s}$. Over one decay time, the sum is $D(0)/\lambda^3$ times the number $I=\int_0^1e^{-2x}(1-x)^2\,dx=(1-e^{-2})/4$. With \mbox{$D(0)=D_0N_xN_yU^2$},
\begin{equation}
  \theta_{\mathrm{rms}}=\frac{\uro\,\mathrm{Re}}{144\pi^2}\Bigl(\frac{ID_0\,N_y}{\nu\,N_x}\Bigr)^{1/2},\qquad \mathrm{Re}=\frac{UN_y}{\nu},
  \label{eq:sq}
\end{equation}
where $D_0$ is set by the collision, with $D_0=18\gamma$ when $D=D_{\mathrm{st}}$. On $1\times N$ nodes, the walk therefore grows as $N^{3/2}$ at a fixed viscosity.

One test on $1\times N$ nodes shows that this walk is the phase error. Figure~\ref{fig:walk}(a) shows that the phase of each replica equals $k$ times the integrated mean flow recorded in the same run, with a correlation of $\vxTcorr$ over the $\vxTreps$ replicas.

Figure~\ref{fig:walk}(b) compares $\hat\theta_{\mathrm{rms}}$ on $1\times N$ nodes with Eq.~\eqref{eq:walk}, with $D$ sampled from single steps before the runs. Where the predicted value lies between $\vxTwinLo$ and $\vxTwinHi$\,rad, at $\vxTwinN$ of the $\vxTcells$ conditions, the measured value lies within a factor of 1.5 of it. Within this window, BGK sits at $\vxTstd$ times the prediction. Outside it, $\vxToutIn$ of the other conditions also lie within a factor of 1.5, and the other $\vxToutOut$, all BGK in \bfsixteen{} above $\vxTwinHi$\,rad, reach up to $\vxToutMax$ times the prediction. On $1\times N$ nodes at $U=\vyUo$ and $\omega=\vpOmA$, the law can also take $D=D_{\mathrm{st}}$, computed from the exact ulp instead of sampled. The measured $\hat\theta_{\mathrm{rms}}$ without the conservation correction is then $\vuLwalk$ times this law on four lattices with $16\le N\le96$ in both formats.

The total mass $M$ walks under SR as the momentum does. Its walk is harmless without a uniform flow, but the mean velocity is the total momentum over the total mass, $\bm J/(36N_xN_y+M)$. With the momentum held, an excess of mass slows a uniform flow by the fraction $[M-M(0)]/(36N_xN_y)$, and a wave carried at $U_{0y}$ lags by
\begin{equation}
  \theta(t)=-\frac{k\,U_{0y}}{36\,N_xN_y}\sum_{s\le t}\bigl[M(s)-M(0)\bigr] .
  \label{eq:mass}
\end{equation}
Runs that restore only the momentum by the correction below carry a uniform flow of $U_{0y}=\vyFlowHi$ across the wave, on $1\times38$ and $1\times96$ nodes in \bfsixteen{} and $1\times96$ in \fpsixteen{}. The phase of every replica follows Eq.~\eqref{eq:mass} with its recorded mass, with a slope of $\vuMslope$ and a correlation of $\vuMcorr$. At $U_{0y}=\vtFlowLo$, the slopes are $\vtMslopeLo$ on $1\times38$ and $1\times96$ nodes, so the slope holds at both flows, but the correlation is lower at the smaller flow. Restoring the mass as well takes $\hat\theta_{\mathrm{rms}}$ to $\vuMred$ times that.

\label{sec:corr}

If the phase error is the walk of conserved totals, holding them removes it. In a periodic box without forcing, the scheme conserves $M$ and $\bm J$, three sums of 16-bit numbers that are accumulated once per step in a wider format, double precision. Every step, the \emph{conservation correction} puts back their defects per node from the initial values, $\delta M=[M(0)-M]/(N_xN_y)$ and $\delta\bm J=[\bm J(0)-\bm J]/(N_xN_y)$, with the weights of the linear equilibrium,
\begin{equation}
  \hat d_i=\fl\Bigl(W_i\Bigl[\frac{\delta M}{36}+\frac{\bm c_i\cdot\delta\bm J}{12}\Bigr]\Bigr),\qquad \hat F_i\leftarrow\fl\bigl(\hat F_i+\hat d_i\bigr).
  \label{eq:corr}
\end{equation}
The same $\hat d_i$ serves every node. It is computed in double precision and rounded once to nearest, and the addition is rounded by SR. The correction is the second condition. It removes the walk of $M$ and $\bm J$ but not that of the staggered momenta, which the same increment at every node leaves unchanged in exact arithmetic on an even number of nodes. At the store floor, their kicks have the variance of those of $J_y$ and $J_x$, because the sums differ only by signs $\pm1$. To first order in the unit roundoff, the rest of the roundoff lies in modes that are damped in this description, as in the problem of Croci and Giles~\cite{Croci2023}. Among them, the wave mode carries the martingale of Eq.~\eqref{eq:sd} in both components. The amplitude receives kicks of variance $\kappa$, and the phase receives kicks of variance $\kappa/3$ when $\kappa=\kappa_{\mathrm{st}}$. The scatter of the viscosity error should then be Eq.~\eqref{eq:sd} and that of the phase $(1/3)^{1/2}$ times it, both growing as $N^{1/2}$ on $1\times N$ nodes. The truncation error, by contrast, falls as $N^{-2}$. Contrary to its usual effect, refinement at a fixed lattice viscosity brings the truncation error below the scatter of the viscosity error, on $1\times N$ nodes and on $N\times N$ nodes, as with the heat equation of Croci and Giles~\cite{Croci2023}.

\begin{figure}
\includegraphics{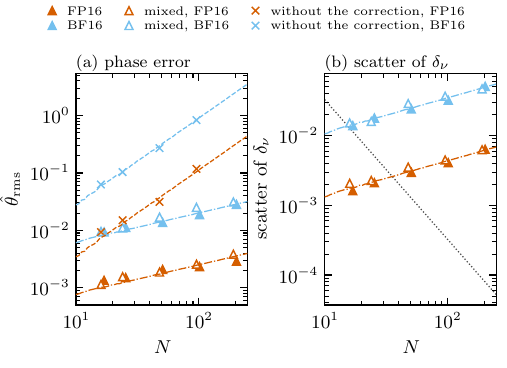}
\caption{\label{fig:size}(a) Phase error $\hat\theta_{\mathrm{rms}}$ and (b) scatter of the viscosity error $\delta_\nu$ against $N$ on $1\times N$ nodes after one decay time, delta-form collision, \mbox{$\omega=\vpOmA$}, without a uniform flow. Fully 16-bit scheme with the conservation correction unless marked. In (a), dash-dotted, $(1/3)^{1/2}$ times Eq.~\eqref{eq:sd} with $\kappa=\kappa_{\mathrm{st}}$; dashed, Eq.~\eqref{eq:walk} with $D=D_{\mathrm{st}}$, without the correction. In (b), dash-dotted, predicted from the store floor, Eq.~\eqref{eq:sd} with $\kappa=\kappa_{\mathrm{st}}$; dotted, the truncation error $k^2/12$ of the LBM, above which the roundoff is the larger error. Points at the same $N$ are shifted slightly apart.}
\end{figure}

Figure~\ref{fig:size} shows the phase error with and without the correction and the scatter of the viscosity error on $1\times N$ nodes. The correction lowers $\hat\theta_{\mathrm{rms}}$ by a factor of $\vuLred$ at $N=48$ and 96. The scatter of the viscosity error that remains is $\vuLsd$ times Eq.~\eqref{eq:sd} with $\kappa=\kappa_{\mathrm{st}}$ averaged over the decay time. This holds at all eighteen conditions, with $16\le N\le\vuNmaxLine$ in both formats and $\omega=\vpOmA$ and $\vpOmB$. The corrected runs on $1\times N$ nodes carry the walk of the staggered momentum $G_y$, and no mean viscosity error is detected on $1\times24$ nodes (Sec.~\ref{sec:square}). Over one decay time, these tests thus show no effect of that walk on the wave. The scatter rises by a factor of $\vuLnu$ when $\omega$ is raised to $\vpOmB$, against $\vuLnuPred$ predicted. The scatter of the phase is $\vuLth$ times that of the viscosity error, against $(1/3)^{1/2}=0.58$. The scatter of the viscosity error in Fig.~\ref{fig:size}(b) grows as $N^{\vbLpB}$ in \bfsixteen{} and $N^{\vbLpH}$ in \fpsixteen{}, against $N^{1/2}$ predicted. It therefore exceeds $k^2/12$ from $N=\vbLnsB$ in \bfsixteen{} and from $\vbLnsH$ in \fpsixteen{}. The predicted values are $\vbNsPred$, and this lattice size scales as $\uro^{-2/5}$. The \bfsixteen{} value is extrapolated below the smallest lattice, $N=\vtNminLine$. These lattices therefore serve the mechanism and its scaling. The comparison of accuracies at useful resolutions is made on $N\times N$ nodes (Sec.~\ref{sec:square}). In Fig.~\ref{fig:size}, the mixed-precision scheme with the same collision and the correction shows that the arithmetic adds nothing measurable on $1\times N$ nodes. In the geometric mean of the ten pairs at $\omega=\vpOmA$, the fully 16-bit scatter of the viscosity error is $\vbLmix$ times the mixed-precision one, and it is $\vbLmixr$ times it over all eighteen pairs. On these lattices, the residual is set by the store.

\subsection{Round-to-nearest and stochastic rounding}
\label{sec:rtn}

Under RtN, the step is deterministic. In mixed-precision BGK runs, the energy of the flow stops decaying at a value that depends on the number format~\cite{Lehmann2022}.

The biases and decay rates below are means over the $\vtRtnStarts$ replicas of Sec.~\ref{sec:meas}. With the delta-form collision at $\omega=\vpOmA$, RtN does not stagnate on $1\times N$ nodes down to \mbox{$\chi=\vuRchi$}. The decay rate over the second half of the run is $\vuRrate$ times that of the reference run. Instead, RtN is biased. Without a uniform flow, the amplitude after one decay time in \bfsixteen{} is low by $\vuRbfLast\%$ on $1\times\vuNmaxLine$ nodes. This bias grows with $N$, from $\vuRbfFortyEight\%$ on $1\times48$ nodes, and is not resolved on $1\times24$ nodes. At the largest lattice, the wave decays $\vuRrateLast$ times as fast as its reference run, so RtN overdamps. In \fpsixteen{}, the bias is resolved only on $1\times\vuNmaxLine$ nodes, where it is $\vuRfpRat$ times that in \bfsixteen{}. The third condition is therefore SR. At $\omega=\vpOmA$ on $1\times N$ nodes without a uniform flow, RtN with BGK in \bfsixteen{} stops the decay of the wave, with a decay rate of $\vuRbgkRate$ times that of the reference run. RtN with the delta-form collision is biased. In \bfsixteen{}, the bias grows faster with $N$ than the roundoff left under SR.

\section{Comparison on square lattices}
\label{sec:square}

The flow is the shear wave of Sec.~\ref{sec:results}, on square lattices of $N\times N$ nodes, where the roundoff can depend on $x$. The walk then averages over $N_x$ and Eq.~\eqref{eq:sd} does not change with $N$, so the schemes are compared on these lattices. The runs use $N=\vwNlist$ at $\omega=\vpOmA$ and $N=\vyNb$, $\vyNa$ and 66 at $\vpOmB$ and $\vpOmC$. They run without a uniform flow and with a uniform flow of $\vyFlowHi$ across the wave or along $x$. At $U=\vyUo$, these lattices and rates give Reynolds numbers $\mathrm{Re}=UN/\nu$ in the range $\vqReNN$. In addition, one comparison of the fully 16-bit and the mixed-precision scheme uses a Taylor--Green vortex without a uniform flow, $\bm u=U(\sin kx\cos ky,-\cos kx\sin ky)$ with the wavenumber $k=2\pi/N$. Its mode consists of the Fourier components of $\bm u$ at $(\pm k,\pm k)$, with their norm as its amplitude, and is followed over one decay time $1/(2\nu k^2)$.

\begin{figure}
\includegraphics{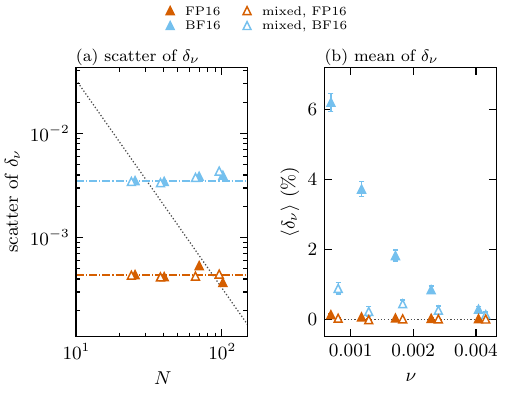}
\caption{\label{fig:square}Scatter and mean of the viscosity error $\delta_\nu$ on $N\times N$ nodes after one decay time, delta-form collision, under SR. Fully 16-bit scheme with the conservation correction unless marked. (a) Scatter against $N$ at $\omega=\vpOmA$ without a uniform flow; dash-dotted, predicted from the store floor, Eq.~\eqref{eq:sd} with $\kappa=\kappa_{\mathrm{st}}$; dotted, the truncation error $k^2/12$ of the LBM, above which the roundoff is the larger error. (b) Mean $\langle\delta_\nu\rangle$ in percent against $\nu$ with the uniform flow across the wave on $38\times38$ nodes; bars, one standard error. Points at the same $N$ or $\nu$ are shifted slightly apart.}
\end{figure}

\subsection{Accuracy against the baseline and the mixed-precision scheme}

Without the conservation correction, the walk of Sec.~\ref{sec:walk} is also observed on $N\times N$ nodes. There, the $N_x$ nodes that share a value of $y$ round independently, so the walk averages and $\hat\theta_{\mathrm{rms}}\propto N_x^{-1/2}$. The exponents are $\vxAa$, near the $-1/2$ of Eq.~\eqref{eq:sq}, and Eq.~\eqref{eq:walk} predicts $\hat\theta_{\mathrm{rms}}$ of the delta-form collision within a factor of 1.5 at $\vxSqpass$ conditions with $N$ in the range $\vxSqN$. Without the conservation correction, $\hat\theta_{\mathrm{rms}}$ of the fully 16-bit scheme with the delta-form collision is $\vyAccTh$ times that of the mixed-precision scheme. At $\vyAccIn$ of $\vtAccN$ conditions it is $0.7$--$1.4$ times as large, with a median of $\vyAccMed$ times. The walk is attributed to the rounding of the stored populations.

Figure~\ref{fig:square}(a) shows the scatter of the viscosity error of the fully 16-bit and the mixed-precision scheme at $\omega=\vpOmA$ without a uniform flow, with the level predicted from the store floor. With the correction, this scatter is $\vwSdTol$ times Eq.~\eqref{eq:sd} with $\kappa=\kappa_{\mathrm{st}}=3\gamma/8$.

Table~\ref{tab:ratio} compares the relative $L_2$ error of the velocity of the fully 16-bit scheme with that of the baseline and of the mixed-precision scheme. In \fpsixteen{}, the error of the fully 16-bit scheme is $\vbLtRA\%$ without a uniform flow and $\vbLtXA\%$ with the flow across at $\omega=\vpOmA$, and $\vbLtRC\%$ and $\vbLtXC\%$ at $\omega=\vpOmC$. It changes little with $N$, whereas that of the baseline grows with $N$, and with $\omega$ faster than that of the fully 16-bit scheme. The error of the fully 16-bit scheme is therefore $\vbBaseHiB$ times that of the baseline on $24\times24$ nodes at $\omega=\vpOmA$ without a uniform flow, and $\vbBaseLoB$ times on $66\times66$ nodes at $\omega=\vpOmC$ with the flow across. The $95\%$ interval of this ratio lies above 1 at $\vbAbove$ of the $\vbNcond$ conditions, all with $N\le38$ and $\omega\le\vpOmB$, and below 1 at $\vbBelow$, among them all $\vbNcondC$ at $\omega=\vpOmC$. The baseline has no correction, and with the flow across its mean phase error reaches $\vbThBase$\,rad. Without a uniform flow, where the mean phase error of the baseline is not resolved, the error of the fully 16-bit scheme is $\vbBaseRestLo$ to $\vbBaseHiB$ times that of the baseline. The mean viscosity error of the baseline is resolved at every condition and reaches $\vbDnuBase\%$, whereas in \fpsixteen{} that of the fully 16-bit scheme is at most $\vbDnuMax\%$. FP16C was chosen before the runs, and the error of the fully 16-bit scheme is $\vbStoreLo$ to $\vbStoreHi$ times that of the baseline with either of the other two 16-bit stores of Lehmann et al.~\cite{Lehmann2022} over the same conditions. Against the mixed-precision scheme, the $L_2$ error of the fully 16-bit scheme is $\vbMixR$ times as large in \fpsixteen{}, and $\vqFrec$ times ($95\%$ interval $\vqFreI$) in the mean over the $\vwNpair$ pairs of both formats at $\omega=\vpOmA$. These pairs have the same collision and the correction, on $N=\vtPairN$, without a uniform flow and with one across the wave or along $x$. This mean is a weighted geometric mean over the conditions, and its interval allows the ratio to differ between conditions. The repository gives the procedure~\cite{lbmlpRepo}. Per condition, the $L_2$ error is $\vqFlo$ to $\vqFhi$ times as large, and the mean is observed to fall with $N$, from $\vqFrecNa$ times on the smallest lattice to $\vqFrecNd$ times on the largest. The excess of the $L_2$ error lies in modes that neither $\kappa$ nor $D$ records and that the correction leaves. On a Taylor--Green vortex at $\omega=\vpOmA$ and $U=\vsU$ on $N=\vsN$, the fully 16-bit $L_2$ error is $\vsFBf$ times the mixed-precision one in \bfsixteen{} and $\vsFFp$ times in \fpsixteen{}.

With an RtN store, the mixed-precision scheme is biased. Its amplitude is low by $\vyStoreAmp\%$ per decay time in \bfsixteen{} without a uniform flow, growing with $N$, while the SR store has zero mean. From \bfsixteen{} to \fpsixteen{}, the bias falls by a factor of at least $\vvStoreRat$ at each lattice.

\subsection{Low viscosity and the mean viscosity error}

In \fpsixteen{}, the mean viscosity error of the fully 16-bit scheme is not resolved at $\omega=\vpOmA$ and reaches $\vbDnuMax\%$ at $\omega=\vpOmC$ with the flow across. In \bfsixteen{}, the $L_2$ error of the fully 16-bit scheme is $\vbMixBf$ times that of the mixed-precision scheme. With the flow across at $\omega=\vpOmC$, its mean viscosity error rises with $N$ to $\vbDnuBfC\%$, against $\vbDnuBfCm\%$ for the mixed-precision scheme. On $24\times24$ nodes at $\omega=\vpOmC$ without a uniform flow, every replica of both schemes diverges in both formats within $\vtDivT$ of a decay time. So do $\vtDivComp$ of the $\vtDivReps$ reference runs started from the \fpsixteen{}-rounded initial state, and every further double-precision run from either rounded initial state. The instability is thus that of the scheme, not of the 16-bit arithmetic, and the condition gives no value. Double-precision runs from the rounded initial state show no growth of that rounding at the other conditions quoted at $\omega\ge\vpOmB$, among them the same lattice and $\omega$ with the flow across~\cite{lbmlpRepo}.

\begin{table}
\caption{\label{tab:ratio}Ratio of the relative $L_2$ error of the velocity of the fully 16-bit scheme to that of the baseline and of the mixed-precision scheme on $N\times N$ nodes after one decay time. The fully 16-bit and the mixed-precision scheme have the delta-form collision and the conservation correction and are rounded by SR. The baseline has the BGK collision, no correction, and a store rounded to nearest. Ratios to the baseline are listed in order of $N$, and those to the mixed-precision scheme are ranges over $N$.}
\begin{ruledtabular}
\begin{tabular}{llccc}
\multicolumn{2}{l}{Condition\footnote{The lattices are $N=\vtPairN$ at $\omega=\vpOmA$ and $N=24$, 38 and 66 otherwise.}} & \multicolumn{3}{c}{Error relative to that of the}\\
 & & baseline\footnote{The format row gives the format of the fully 16-bit scheme and of the store of the mixed-precision scheme. The baseline stores in FP16C.} & \multicolumn{2}{c}{mixed-precision scheme}\\
$\omega$ & $U_{0y}$ & \fpsixteen{} & \fpsixteen{} & \bfsixteen{}\\
\hline
$\vpOmA$ & 0 & $\vbTBRA$ & $\vbTFRA$ & $\vbTHRA$\\
 & $\vyFlowHi$ & $\vbTBXA$ & $\vbTFXA$ & $\vbTHXA$\\
$\vpOmB$ & 0 & $\vbTBRB$ & $\vbTFRB$ & $\vbTHRB$\\
 & $\vyFlowHi$ & $\vbTBXB$ & $\vbTFXB$ & $\vbTHXB$\\
$\vpOmC$ & 0\footnote{For $N=38$ and 66, because the runs on $24\times24$ nodes diverge.} & $\vbTBRC$ & $\vbTFRC$ & $\vbTHRC$\\
 & $\vyFlowHi$ & $\vbTBXC$ & $\vbTFXC$ & $\vbTHXC$\\
\end{tabular}
\end{ruledtabular}
\end{table}

Under SR, the fully 16-bit and the mixed-precision scheme also lose amplitude on average, the fully 16-bit scheme more. This is measured by $\langle\delta_\nu\rangle$. Figure~\ref{fig:square}(b) shows that, with the flow across the wave, the mean viscosity error of the fully 16-bit scheme in \bfsixteen{} increases as the viscosity falls, faster than in proportion to $1/\nu$. The figure includes two further rates, $\omega=\vpOmD$ and $\vpOmE$. Over the $\vpMixN$ conditions in \bfsixteen{} where the mean viscosity error of the fully 16-bit scheme is resolved, that of the mixed-precision scheme is at most $\vpMixMax$ times as large, with a median of $\vpMixMed$. On the Taylor--Green vortex, the mean viscosity error of the fully 16-bit scheme is not resolved.

With the flow across the wave, the mean viscosity error is consistent with second order in the unit roundoff. On $24\times24$ nodes at $\omega=\vpOmB$ with the flow across, formats with $\vtEpsBits$ significand bits, counting the implicit bit, give the order $\vpEps$. They range from one bit coarser than \bfsixteen{} to one bit coarser than \fpsixteen{}. At $\omega=\vpOmC$ with the flow across, the \fpsixteen{} mean viscosity error against the \bfsixteen{} one on the same lattices gives the order $\vqFpOrder$.

In \bfsixteen{} with the flow across the wave, a momentum budget accounts for the mean viscosity error through the Reynolds stress of the roundoff. Let $\psi$ be the Fourier coefficient of $u_x$ at the wavenumber $k$ of the wave, and let $\delta\bm u=\hat{\bm u}-\bm u_{\mathrm{ref}}$ be the difference from the reference run. Let $S(k)$ be the Fourier coefficient of $\overline{\delta u_x\delta u_y}$ at the same wavenumber $k$, normalized as $\psi$, where the overline denotes the average over $x$. Averaging the momentum equation over $x$ and taking its Fourier coefficient at $k$ gives $d(\hat\psi/\psi_{\mathrm{ref}})/dt=-i\sin(k)\,S(k)/\psi_{\mathrm{ref}}$ to second order in $\delta\bm u$, where $\sin(k)$ replaces $k$ because the derivative on the lattice is a central difference. The real part of this term is evaluated with the stress measured in the same runs, integrated over the run and averaged over the replicas, with no fitted constant, as a prediction of the mean viscosity error. The prediction is $\vpPLs$ times the measured mean viscosity error of the fully 16-bit scheme on $38\times38$ nodes at $\omega=\vpOmC$ and on $24\times24$ nodes at $\vpOmB$, respectively. For the mixed-precision scheme, the prediction is $\vpPLm$ times its mean viscosity error on $38\times38$ nodes. The budget omits the nonequilibrium part of the stress. The modes that depend on $x$ carry the stress. On $1\times N$ nodes, there are no such modes, and no mean viscosity error is detected there. At $\omega=\vpOmA$, $\vpOmB$ and $\vpOmC$ in \bfsixteen{}, none of the $\vtLn$ means on $1\times24$ nodes departs from zero by more than $\vqLz$ standard errors.

\section{Discussion}
\label{sec:discussion}

Croci and Giles~\cite{Croci2023} left nonlinear and hyperbolic problems open. The base flow here solves a linear equation, but the roundoff perturbations obey the Navier--Stokes equations linearized about it to first order, and their quadratic terms act at second order. What the scheme changes is the sum of the roundoff over modes. A periodic scheme keeps the conserved totals, the mode that Croci and Giles~\cite{Croci2023} exclude by fixing the boundary values. The rounding of its stored populations makes these totals walk. Advection, a nonlinearity of the problem rather than of the scheme, turns a walk of the mean momentum into a displacement of the whole flow that grows as $t^{3/2}$. A conservative periodic finite-difference solver of the Navier--Stokes equations is expected to show the same walk and displacement, and the conservation correction would apply to it equally. For the heat equation, it would show only the walk. In the LBM, the quadratic part of the equilibrium, which carries advection, acts on a conserved total. A linear equilibrium removes the displacement but not the walk.

The three conditions are not specific to 16 bits, because the write-back scales with the spacing of the arithmetic and the walk with that of the store. The role of SR is where this scheme departs from the finite-difference schemes of Croci and Giles~\cite{Croci2023}. With the delta-form collision at $\omega=\vpOmA$, RtN does not stagnate down to the smallest decrement tested. Where RtN does not stagnate, SR is needed because RtN is biased, by an amount that grows with $N$ in \bfsixteen{}.

The results are for a decaying shear wave of a D2Q9 scheme with shifted storage in a periodic box of one wavelength. In addition to the shear wave, only the $L_2$ errors of the fully 16-bit and the mixed-precision scheme and the mean viscosity error at $\omega=\vpOmA$ were measured on a Taylor--Green vortex. The results cover $N\le\vuNmaxLine$ on $1\times N$ and $N\le\vwNmax$ on $N\times N$ nodes, a uniform flow up to the wave amplitude and one decay time, with emulated rounding. They reach $\omega=\vpOmC$, on $1\times N$ nodes only in single steps and in the mean viscosity error. The correction presumes a periodic box without forcing. Collisions that rebuild every population from moments are expected to write back the defect of what they rebuild. Regularized~\cite{Latt2006} and cumulant~\cite{Geier2015} collisions are of this kind and, without a delta form, may not meet the first condition. Other routes to the same totals exist. Integer lattice gases conserve them by construction~\cite{Boghosian1997}, and compensated time stepping reduces the drift of the total mass of a 16-bit shallow-water model~\cite{Klower2022}. A global correction of the mass lost at curved walls is used in the LBM~\cite{Sanjeevi2018}.

\section{Conclusion}
\label{sec:conclusion}

In a lattice Boltzmann method in 16-bit arithmetic, and for the flow studied here, the growing roundoff error acts through the conserved moments. The fully 16-bit scheme meets the three conditions, tested over a single decay time. The first is a collision that keeps the defect of its rebuilt equilibrium out of the conserved moments, as the delta-form collision does and BGK does not. The second is a conservation correction that restores the total mass and momentum once per step from sums accumulated in a wider format. It removes the displacement of the flow by the walk of these totals. The third is SR, without which the delta-form collision is biased by an amount that grows with the lattice size in \bfsixteen{}. The correction does not restore two staggered momenta that the scheme conserves on lattices with an even number of nodes. Over one decay time, the tests on $1\times N$ nodes show no effect of the walk of the staggered momentum $G_y$ on the wave. On $1\times N$ nodes without a uniform flow, the roundoff that remains in the wave mode is that of the rounding of the stored populations, which the mixed-precision scheme shares. On $N\times N$ nodes in \fpsixteen{}, the relative $L_2$ error of the velocity of the fully 16-bit scheme goes from $\vbBaseHiB$ times that of the baseline to $\vbBaseLoB$ times as $N$ and $\omega$ grow. It is smaller than that of the baseline at every condition at $\omega=\vpOmC$. With the three conditions, the $L_2$ error of the fully 16-bit scheme remains $\vbMixR$ times that of the mixed-precision scheme in \fpsixteen{}. Under SR, the fully 16-bit and the mixed-precision scheme lose amplitude on average, the fully 16-bit scheme more, and the mean viscosity error grows as the viscosity falls. With a uniform flow across the wave at $\omega=\vpOmB$ and $\vpOmC$, it is of about second order in the unit roundoff, and in \bfsixteen{} the Reynolds stress of the roundoff accounts for that of the fully 16-bit scheme. Whether the three conditions keep the growing roundoff error in check beyond one decay time, or in flows with walls, forcing, or turbulence, is open.

\begin{acknowledgments}
This work is partially supported by MEXT as ``Project for Establishment of a Center for Advanced HPC-AI Development Support''.
\end{acknowledgments}

\paragraph*{AI Use Disclosure.}
This study was carried out within a project that explores research workflows built with generative AI. Claude Code (Anthropic) with the models Claude Opus 5, Claude Opus 5.5 and Claude Fable 5.2 (Sec.~\ref{sec:methods}) wrote the emulator of low-precision arithmetic, the simulation and analysis scripts and the scripts that generate every number and figure. It ran the simulations and analyses and drafted the text under the direction of the author.
The author posed the research question, set the scope, checked every result and claim, and approved every change to the code and the text.
The author read the manuscript and checked each cited reference against the original publication.

\paragraph*{Data availability.}
The data that support the findings of this article, the emulator, and the analysis scripts are publicly available~\cite{lbmlpRepo}. They include the records of every run, the scripts that generate every number and figure, and the dated records of the predictions and criteria set before the runs, with every verdict, including those that failed.

\appendix*

\section{Operation order}
\label{app:coll}

The moments are accumulated in population index order, $\hat S=\sum_i\hat F_i$ and $\hat{\bm Q}=\sum_i\bm c_i\hat F_i$, giving $\delta\hat\rho=\fl(\hat S/36)$, $\hat\rho=\fl(\fl(36+\hat S)/36)$ and $\hat{\bm u}=\fl(\hat{\bm Q}/\fl(36+\hat S))$. In Eq.~\eqref{eq:Feqhat}, $\hat{\bm u}\cdot\hat{\bm u}=\fl(\fl(\hat u_x^2)+\fl(\hat u_y^2))$, and the sums of Eq.~\eqref{eq:proj} run in the same order. Under SR, $53-p$ random bits are added to the double-precision significand of a normal result, and a subnormal result is rounded with a uniform variate of 53 bits (generator splitmix64). In the mixed-precision scheme, the same kernel runs with every operation rounded to \fpthirtytwo{} by RtN, followed by one pass that rounds each population to the 16-bit format by SR.

\bibliography{refs}

\end{document}